# Variational Quantum Eigensolver Potential Energy Curves of Dicarbon and Thioformaldehyde: Role of the Active Space, Reference Determinant, and Orbital Choice

**Nambury Surendra Babu**

Department of Chemistry, College of Natural and Mathematical Sciences,
University of Dodoma, Dodoma, Tanzania
e-mail: nambury@udom.ac.tz

## Abstract

The variational quantum eigensolver (VQE) with a unitary coupled-cluster singles and doubles (UCCSD) ansatz was applied to the ground-state potential energy curves of dicarbon ($C_2$) and thioformaldehyde ($CH_2S$), two classical benchmarks for strong static correlation. The active-space Hamiltonians were mapped onto qubits with the Jordan–Wigner transformation (one qubit per spin orbital), and the UCCSD circuits were simulated on a noiseless exact statevector simulator with analytic adjoint gradients and the L-BFGS-B optimizer. After validation on $H_2$, LiH, and $H_2O$ (deviations $\leq$ 0.0003 $\mathrm{m}E_\mathrm{h}$ from active-space-exact references), a multiroot complete active space configuration interaction (CASCI) screening showed that a (4e, 4o) space (8 qubits) predicts a triplet ground state for $C_2$ because it contains only one component of the degenerate $1\pi_\mathrm{g}$ pair, whereas the symmetric (6e, 6o) and (8e, 8o) spaces (12 and 16 qubits) give the correct singlet. In the (6e, 6o) space (12 qubits, 117 variational parameters) with restricted Hartree–Fock (RHF) orbitals, VQE reproduces CASCI within 0.43–1.33 $\mathrm{m}E_\mathrm{h}$ for $R$(C–C) $\leq$ 1.5 Å, but the error rises to 10.7–16.4 $\mathrm{m}E_\mathrm{h}$ for $R \geq$ 1.6 Å. The failure is traced to a change of the RHF determinant to a symmetry-broken $3\sigma_\mathrm{g}^2 1\pi_\mathrm{u}^2$ configuration whose weight in the CASCI wave function drops to 0.024–0.052; neither a spin penalty nor a different optimizer removes it. Using complete active space self-consistent field (CASSCF) natural orbitals lowers the VQE error to 0.43–1.61 $\mathrm{m}E_\mathrm{h}$ along the whole $C_2$ curve and to 0.09–1.02 $\mathrm{m}E_\mathrm{h}$ for the C–S stretch of $CH_2S$. With cc-pVDZ basis sets, VQE gives $r_\mathrm{e}$ = 1.2598 Å and $\omega_\mathrm{e}$ = 1871 $\mathrm{cm}^{-1}$ for $C_2$ and $r_\mathrm{e}$(C–S) = 1.6367 Å for $CH_2S$. The 12-qubit UCCSD circuit requires 9 672 CX gates (depth 11 839) with all-to-all connectivity; routing on a 127-qubit heavy-hex device raises its depth 3.2-fold, to 38 244, and lowers its estimated fidelity to about $10^{-48}$, so that execution on current hardware will require more compact ansätze and error mitigation.

# 1. INTRODUCTION

Small molecules have served as the primary test systems for the variational quantum eigensolver (VQE) since its introduction [1, 2]. $H_2$, LiH, $BeH_2$, and $H_2O$ have been studied extensively on noiseless simulators and on near-term hardware [3–5], and the methodology has been surveyed in several reviews [6–11]. Most of these benchmarks, however, are dominated by a single determinant near equilibrium, so they probe only weakly the regime in which quantum algorithms are expected to be most useful: strong static correlation and near-degenerate electronic states.

Dicarbon ($C_2$) is a long-standing stress test for single-reference methods. Near-degeneracy of its $2\sigma_u$, $1\pi_u$, and $3\sigma_g$ orbitals gives the $X^1\Sigma_g^+$ ground state pronounced multireference character despite only 12 electrons [12, 13], and full configuration interaction (FCI) studies have shown that its low-lying singlet states undergo avoided crossings at stretched bond lengths [12]. The nature of its bonding has also been debated, with valence-bond analyses proposing a weak fourth bond [14–16] and others disputing this interpretation while agreeing on the multireference character of the wave function [17]. Thioformaldehyde ($CH_2S$), the sulfur analog of formaldehyde, is a benchmark for excited-state potential energy surfaces and intersystem crossing [18, 19]; its ground-state structure is accurately known from rotational spectroscopy [20, 21]. Stretching its C=S double bond produces a gradual increase in static correlation, which contrasts with the abrupt changes in $C_2$.

Systematic VQE studies of the potential energy curves of these two molecules are scarce. In this work, VQE with a unitary coupled-cluster singles and doubles (UCCSD) ansatz [22] is used to compute the ground-state potential energy curves of $C_2$ and $CH_2S$ after validation on $H_2$, LiH, and $H_2O$. Beyond reporting the energies, the study aims (i) to establish a reproducible procedure for selecting the active space; (ii) to identify the origin of VQE failures at stretched geometries by analyzing the weight of the reference determinant, the spin of the VQE state, and the role of parameter initialization; (iii) to test whether orbital choice removes these failures; (iv) to examine the effect of a larger basis set on spectroscopic constants; and (v) to estimate the hardware cost of the resulting circuits.

# 2.COMPUTATIONAL METHODS

## 2.1Molecules and Geometries

The $C_2$ potential energy curve was computed for $R$(C–C) = 1.0–2.0 Å in steps of 0.1 Å, with an additional point at 1.243 Å. For $CH_2S$, the planar $C_{2v}$ structure was taken from the semiexperimental equilibrium geometry of Müller et al. [21] ($r$(C–H) = 1.0853 Å, ∠HCS =

121.76°), and $R$(C–S) was varied from 1.4 to 2.3 Å with the other coordinates fixed (equilibrium value 1.609 Å). The validation molecules were $H_2$ ($R$ = 0.735 Å), LiH ($R$ = 1.595 Å), and $H_2O$ ($r$(O–H) = 0.9572 Å, ∠HOH = 104.5°).

## 2.2 Hamiltonians and Active Spaces

Molecular integrals were computed with PySCF 2.14 [23, 24] in the STO-3G [25] and cc-pVDZ [26] basis sets. Doubly occupied orbitals outside the active space were frozen, and their mean field was included in an effective one-electron operator. The active-space Hamiltonian was converted into a second-quantized operator with Qiskit Nature 0.7.2 [27] and mapped onto qubits with the Jordan–Wigner transformation [28], so that an active space of $N_{\text{orb}}$ spatial orbitals requires $2N_{\text{orb}}$ qubits. Candidate active spaces for $C_2$ were screened with multiroot CASCI calculations [29]: the ten lowest roots were computed, and the total spin $\langle \hat{S}^2 \rangle$ of each root was evaluated, so that the lowest singlet and triplet states could be identified unambiguously (Table 2, Fig. 1). The (6e, 6o) active space was adopted for $C_2$ and $CH_2S$.

## 2.3 Qubit Encoding of the Active-Space Problem

The active-space electronic Hamiltonian, $\hat{H} = E_{\text{core}} + \sum_{pq} h_{pq} a_p^\dagger a_q + \frac{1}{2} \sum_{pqrs} g_{pqrs} a_p^\dagger a_r^\dagger a_s a_q$, in which the indices run over spin orbitals, was encoded on $N_{\text{q}} = 2N_{\text{orb}}$ qubits, one qubit per spin orbital, with $|1\rangle$ and $|0\rangle$ denoting an occupied and an empty spin orbital. Under the Jordan–Wigner transformation, $a_j^\dagger = \frac{1}{2}(X_j - iY_j) \otimes Z_{j-1} \otimes \cdots \otimes Z_0$ [28], the Hamiltonian becomes a weighted sum of Pauli strings, $\hat{H} = \sum_i c_i P_i, \qquad P_i \in \{I, X, Y, Z\}^{\otimes N_q}$; the strings of $Z$ operators preserve the fermionic anticommutation relations and make the encoded operators non-local. For $C_2$ in the (6e, 6o) space, the encoded Hamiltonian contains 382 non-identity Pauli strings, which fall into 155 qubit-wise commuting measurement groups (18 groups if general commutation is allowed). The spin orbitals were ordered with all α qubits followed by all β qubits, which is the Qiskit Nature convention. For the (6e, 6o) space, $N_{\text{q}} = 12$ and the register spans a $2^{12} = 4096$-dimensional Hilbert space; the sector with three α and three β electrons, which is the CASCI space, has dimension $\text{C}(6,3)^2 = 400$. The spin-conserving UCCSD operators used here preserve both electron numbers, so that the VQE state remains in this sector. The other systems require 4 qubits ($H_2$), 10 qubits (LiH), and 8 qubits ($H_2O$) (Tables 1 and 7), and the (4e, 4o), (6e, 6o), and (8e, 8o) spaces screened for $C_2$ correspond to 8, 12, and 16 qubits (Table 2).

## 2.4 Ansatz and Exact Statevector Simulation

The UCCSD ansatz of Qiskit Nature was built on the Hartree–Fock reference state $|\Phi_0\rangle$:

$$|\Psi(\boldsymbol{\theta})\rangle = \prod_k \exp(-i\theta_k \hat{G}_k)|\Phi_0\rangle \tag{1}$$

where $\hat{G}_k = \mathrm{i}(\hat{\tau}_k - \hat{\tau}_k^\dagger)$ are the Hermitian generators of the spin-conserving single and double excitations $\hat{\tau}_k$, applied once each in the order generated by Qiskit Nature (one Trotter step [30]). For the (6e, 6o) space, the ansatz contains 18 single and 99 double excitations (117 parameters). Because $\hat{G}_k^3 = \hat{G}_k$ for fermionic excitation generators, each factor in Eq. (1) can be evaluated exactly as

$$\exp(-i\theta\hat{G}) = \hat{I} - i\sin(\theta)\hat{G} + [\cos(\theta) - 1]\hat{G}^2 \tag{2}$$

The energy $E(\boldsymbol{\theta}) = \langle\Psi(\boldsymbol{\theta})|\hat{H}|\Psi(\boldsymbol{\theta})\rangle$ was therefore evaluated by exact statevector propagation with the sparse qubit operators $\hat{H}$ and $\hat{G}_k$ exported from Qiskit, and analytic gradients were obtained by reverse-mode (adjoint) differentiation [31]. This implementation reproduced the energies of the Qiskit Estimator primitive for the same circuits to within $3 \times 10^{-13}$ $E_\mathrm{h}$ at random parameter values. Parameters were optimized with L-BFGS-B [32] (gradient tolerance $10^{-8}$). Unless stated otherwise, optimizations were started both from $\boldsymbol{\theta} = 0$ (the Hartree–Fock state) and from three random points drawn from a normal distribution with standard deviation 0.05, and the lowest energy is reported.

## 2.3 Quantum Circuit and Hybrid Quantum–Classical Workflow

The reference state $|\Phi_0\rangle$ was prepared on the register by applying $X$ gates to the three lowest α and the three lowest β qubits. After the Jordan–Wigner transformation, each single-excitation generator $\hat{G}_k$ expands into two mutually commuting Pauli strings and each double-excitation generator into eight, so that the 18 single and 99 double excitations of the (6e, 6o) UCCSD ansatz comprise $18 \times 2 + 99 \times 8 = 828$ Pauli rotations $\exp(-\mathrm{i}\varphi_j P_j)$, whose angles are fixed multiples of the 117 independent parameters $\theta_k$. Because the strings that belong to one excitation commute, each factor in Eq. (1) is reproduced exactly by their product, and the Trotter error arises only from the ordering of non-commuting excitations [30]. Each Pauli rotation is compiled into single-qubit basis changes ($H$ or $R_x(\pi/2)$ on the qubits that carry $X$ or $Y$), a ladder of CX gates that accumulates the parity of the participating qubits on one qubit, a single $R_z$ rotation, and the inverse ladder and basis changes, so that a string of weight $w$ costs $2(w - 1)$ CX gates.

In the hybrid quantum–classical VQE loop, the quantum register prepares $|\Psi(\boldsymbol{\theta})\rangle$, the energy $E(\boldsymbol{\theta}) = \sum_i c_i \langle P_i \rangle$ is obtained from measurements of the Pauli strings, and a classical optimizer updates $\boldsymbol{\theta}$; by the variational principle, $E(\boldsymbol{\theta})$ cannot fall below the exact energy of the active-space Hamiltonian. In this work, the quantum register was emulated by noiseless statevector simulation (4096 complex amplitudes for 12 qubits), which is equivalent to infinitely many measurement shots without sampling or hardware noise. The adjoint differentiation used here requires access to the full statevector and is therefore possible only in simulation; on hardware, gradients would have to be estimated from additional circuit evaluations (parameter-shift or finite-difference rules), which multiplies the number of circuit executions per optimization step.

## 2.6 Orbital Choice and Diagnostics

Two orbital sets were compared. In protocol A, the canonical RHF orbitals were used, as in a default Qiskit Nature workflow. In protocol B, the orbitals were the natural orbitals of a state-specific singlet CASSCF(6,6) calculation [29]; to avoid convergence to excited CASSCF solutions, each geometry was started from the RHF orbitals, the CASCI natural orbitals, and the converged orbitals of all other geometries, and the lowest singlet solution was retained. In protocol B, the reference determinant $|\Phi_0\rangle$ is built from the three most strongly occupied natural orbitals. The reference for the VQE error is the exact (CASCI) energy in the same orbital basis: CASCI(6,6) on RHF orbitals for protocol A and the CASSCF(6,6) energy for protocol B. Along each curve, the weight $w_{\mathrm{ref}} = |c_0|^2$ of the RHF determinant in the CASCI singlet wave function, the occupation $n_{\mathrm{LUNO}}$ of the lowest unoccupied natural orbital, the singlet–triplet gap $\Delta E_{\mathrm{ST}}$ of the active space, and $\langle \hat{S}^2 \rangle$ of each VQE state were recorded. A spin-penalized cost function [33], $E(\boldsymbol{\theta}) + \mu(\langle \hat{S}^2 \rangle)^2$ with $\mu = 1\ E_{\mathrm{h}}$, was also tested.

## 2.7 Optimizer and Initialization Study

To examine the reported sensitivity to initialization, VQE was repeated for $C_2$ at $R$ = 1.243 and 1.6 Å and for $CH_2S$ at 1.609 Å with four optimizers (L-BFGS-B with analytic gradients, L-BFGS-B and SLSQP with finite-difference gradients, and the gradient-free COBYLA method), each started from $\boldsymbol{\theta} = 0$ and from a random point.

## 2.8 Spectroscopic Constants and Hardware Cost

Protocol B was repeated with the cc-pVDZ basis set near the equilibrium geometries. Equilibrium bond lengths and, for $C_2$, harmonic frequencies were obtained from quartic polynomial fits, with $\omega_e = (2\pi c)^{-1}(k/\mu)^{1/2}$, *where* k is the curvature at the minimum and $\mu$ = 6.000 u. To estimate the hardware cost, the UCCSD circuits were transpiled with Qiskit 1.2.4 [34] (optimization level 1) to the gate set {CX, $R_z$, SX, X} with all-to-all connectivity and to the heavy-hex coupling map and native gates of a 127-qubit IBM device model (FakeSherbrooke). A lower bound on the circuit fidelity was estimated as $F \approx (1 - \varepsilon_{2q})^{N2q}(1 - \varepsilon_{1q})^{N1q}$ from the median gate errors of the device model, $\varepsilon_{2q} = 8.0 \times 10^{-3}$ and $\varepsilon_{1q} = 2.1 \times 10^{-4}$. The transpilation decomposed every Pauli-evolution gate into the native gates above and, for the heavy-hex map, placed the 12 logical qubits on the device layout and inserted SWAP gates to route two-qubit gates between non-adjacent qubits (each device qubit couples to at most three neighbours); the native two-qubit gate of the device model is the echoed cross-resonance (ECR) gate. The resulting gate counts and depths are given in Table 7 and Fig. 5. Because the routing is stochastic, the heavy-hex values depend on the transpiler seed: for six seeds, the ECR counts ranged from 12 279 to 14 196 and the depths from 38 236 to 43 220.

# 3. RESULTS AND DISCUSSION

## 3.1 Validation

Table 1 summarizes the validation results. VQE reproduces FCI for $H_2$ to numerical precision and the CASCI(4,4) energy of $H_2O$ within 0.0003 m$E_h$. For LiH, VQE coincides with the frozen-core CASCI energy; the difference of 0.227 m$E_h$ from the all-electron FCI energy is the frozen-core error and is not attributable to VQE. Comparisons with FCI and with CASCI therefore measure different quantities and should not be mixed.

**Table 1.** VQE-UCCSD ground-state energies of the validation molecules (STO-3G) compared with exact references

| Molecule | Qubits | Active space | Parameters | $E_{VQE}$, $E_h$ | Reference, $E_h$ | $\Delta E$, m$E_h$ |
|---|---|---|---|---|---|---|
| $H_2$ | 4 | full (2e, 2o) | 3 | –1.137306 | –1.137306 (FCI) | 0.0000 |
| LiH | 10 | frozen core (2e, 5o) | 24 | –7.882175 | –7.882175 (CASCI(2e, 5o)[a]) | 0.0000 |
| $H_2O$ | 8 | (4e, 4o) | 26 | –74.970503 | –74.970503 (CASCI(4e, 4o)) | 0.0003 |

[a] All-electron FCI: $-7.882402\ E_h$; the difference from frozen-core CASCI ($-0.227\ \mathrm{m}E_h$) is the frozen-core error.

## 3.2 Active-Space Selection for $C_2$

At $R = 1.243$ Å, the RHF/STO-3G orbital sequence of $C_2$ is $1\sigma_g^2 1\sigma_u^2 2\sigma_g^2 2\sigma_u^2 1\pi_u^4$, with $3\sigma_g$ and the degenerate $1\pi_g$ pair as the lowest virtual orbitals. Table 2 and Fig. 1 show the results of the multiroot screening. The full-valence (8e, 8o) space gives a singlet ground state at $-74.689783\ E_h$, $49.6\ \mathrm{m}E_h$ below the lowest triplet. In contrast, the (4e, 4o) space places a triplet lowest ($-74.521769\ E_h$), $45.7\ \mathrm{m}E_h$ below the lowest singlet. The origin of this failure is the composition of the space: selecting the two highest occupied and two lowest virtual orbitals includes $1\pi_u^x$, $1\pi_u^y$, $3\sigma_g$, and only one component of the degenerate $1\pi_g$ pair, so the active space itself breaks the cylindrical symmetry of the molecule. The symmetric (6e, 6o) space ($2\sigma_u$, $1\pi_u$, $3\sigma_g$, $1\pi_g$) restores the singlet ground state ($-74.644544\ E_h$, $\Delta E_{ST} = 48.7\ \mathrm{m}E_h$) and lies $45.2\ \mathrm{m}E_h$ above the full-valence energy (Fig. 1). On the common energy scale of Fig. 1, the lowest state of the (4e, 4o) space, a triplet, lies $168.0\ \mathrm{m}E_h$ above the (8e, 8o) singlet, whereas the lowest states of the (6e, 6o) and (8e, 8o) spaces are singlets, so that the effect of the incomplete $1\pi_g$ set is directly visible. The orbital content of each space is listed in Table 2. Active spaces for molecules with degenerate orbitals should therefore contain complete degenerate sets, and candidate spaces should be checked with a multiroot solver and an explicit spin analysis, since a single-root solver can converge to the wrong spin state when the two are close in energy.

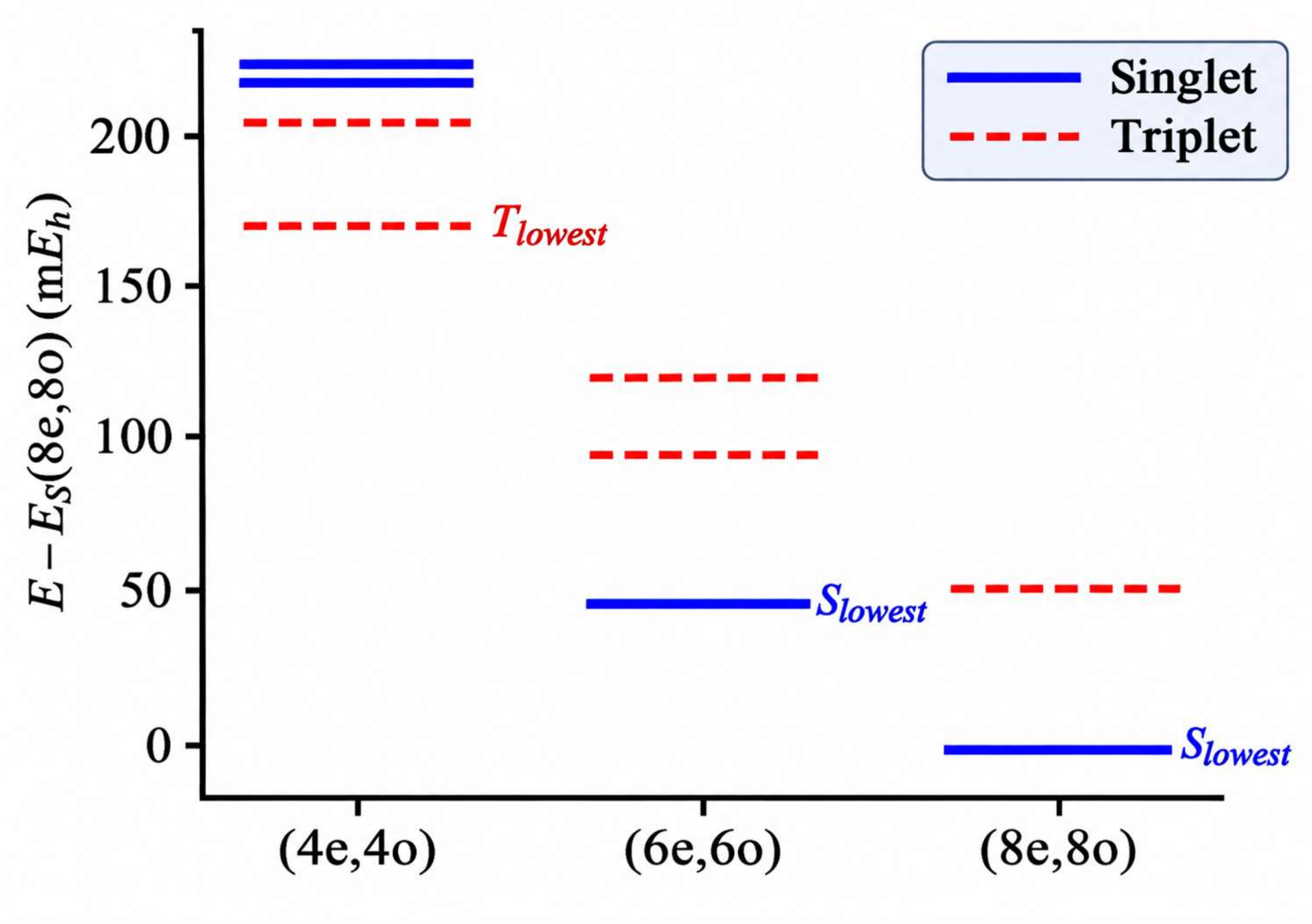

**Fig. 1.** Lowest CASCI roots of $C_2$/STO-3G at $R$ = 1.243 Å in the (4e, 4o), (6e, 6o), and (8e, 8o) active spaces, relative to the (8e, 8o) singlet ground state. Solid lines denote singlets and dashed lines triplets; the label marks the lowest state of each space

**Table 2.** Multiroot CASCI screening of active spaces for $C_2$/STO-3G at $R$ = 1.243 Å (RHF orbitals)

| Active space | Qubits | Active orbitals | Lowest state | $E(\mathrm{S}_0)$, $E_\mathrm{h}$ | $E(\mathrm{T}_1)$, $E_\mathrm{h}$ | $\Delta E_{\mathrm{ST}}$, m$E_\mathrm{h}$ |
| --- | --- | --- | --- | --- | --- | --- |
| (4e, 4o) | 8 | $1\pi_u^x$, $1\pi_u^y$, $3\sigma_g$, $1\pi_g^x$ | triplet | –74.476055 | –74.521769 | –45.7 |
| (6e, 6o) | 12 | $2\sigma_u$, $1\pi_u$, $3\sigma_g$, $1\pi_g$ | singlet | –74.644544 | –74.595864 | 48.7 |
| (8e, 8o) | 16 | $2\sigma_g$, $2\sigma_u$, $1\pi_u$, $3\sigma_g$, $1\pi_g$, $3\sigma_u$ | singlet | –74.689783 | –74.640151 | 49.6 |

$\Delta E_{\mathrm{ST}} = E(\mathrm{T}_1) - E(\mathrm{S}_0)$; a negative value indicates a triplet ground state within the active space.

### 3.3 $C_2$ Potential Energy Curve

Table 3 and Fig. 2 present the $C_2$ results. The potential energy curves are plotted in Fig. 2a and the corresponding VQE errors in Fig. 2b. With RHF orbitals (protocol A), VQE reproduces CASCI(6,6) within 0.43–1.33 m$E_\mathrm{h}$ for $R \leq 1.5$ Å, which is within chemical accuracy (1.6 $mE_h$). The residual error grows smoothly with $R$ and reflects the incompleteness of the one-step UCCSD ansatz. For $R \geq 1.6$ Å, the error jumps to 10.7–16.4 $mE_h$ for the best of four starting points and to 29.9–48.3 $mE_h$ when the optimization starts from $\boldsymbol{\theta} = 0$ (the Hartree–Fock state), as shown in Fig. 2b.

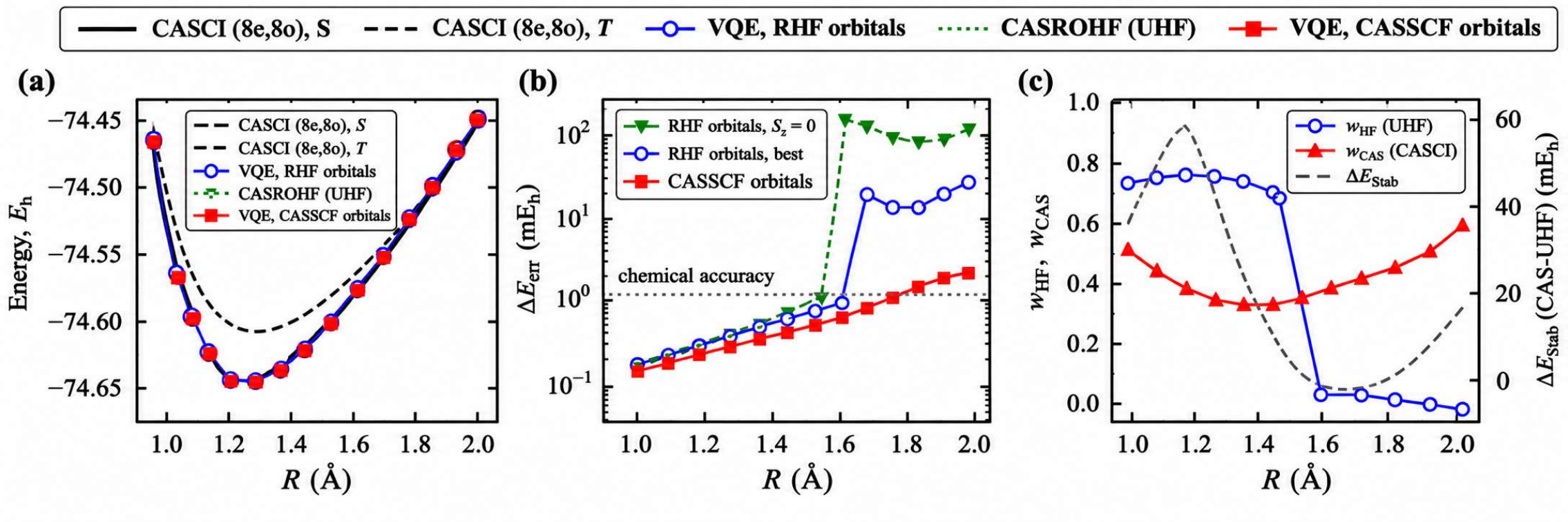

**Fig. 2.** $C_2$/STO-3G, (6e, 6o) active space: (a) potential energy curves from CASCI on RHF orbitals (singlet and triplet), CASSCF, and VQE with RHF and CASSCF orbitals; (b) VQE error relative to the exact active-space energy (logarithmic scale) for RHF orbitals started from $\boldsymbol{\theta} = 0$, RHF orbitals (best of four starts), and CASSCF natural orbitals; the dotted line marks chemical accuracy (1.6 $mE_h$); (c) weight of the RHF determinant in the CASCI singlet wave function, occupation of the lowest unoccupied CASSCF natural orbital, and singlet–triplet gap of the active space.

The diagnostics in Fig. 2c, which are tabulated in Table 3, identify the cause. Between 1.5 and 1.6 Å, the RHF solution changes its occupation from $2\sigma_u^2 1\pi_u^4$ to $2\sigma_u^2 3\sigma_g^2 1\pi_u^2$, with only one component of $1\pi_u$ occupied. This determinant breaks the cylindrical symmetry of the molecule and is a poor reference: its weight in the CASCI(6,6) singlet wave function falls from 0.707–0.768 at $R \leq 1.5$ Å to 0.024–0.052 at $R \geq 1.6$ Å. A one-step UCCSD ansatz built on a determinant with a few percent weight cannot reach the exact wave function, and the optimization landscape acquires local minima.

The CASCI(6,6) singlet–triplet gap decreases from 48.7 $mE_h$ at 1.243 Å and becomes slightly negative (by 1.4–4.1 $mE_h$) at $R$ = 1.6, 1.7, 1.8 Å, so the singlet–triplet near-degeneracy coincides with the failure region. However, three observations show that it is not the cause. First, VQE started from $\boldsymbol{\theta} = 0$ converges to pure singlets ($\langle \hat{S}^2 \rangle = 0.000$) at all geometries, yet with large errors. Second, the lower energies reached from random starts at $R \geq 1.6$ Å correspond to spin-contaminated states ($\langle \hat{S}^2 \rangle$ = 1.03–1.56), and the spin penalty only returns the singlet solution obtained from $\boldsymbol{\theta} = 0$. Third, with CASSCF natural orbitals (protocol B), VQE passes through the same region with errors (Fig. 2b) of 0.43–1.61 $mE_h$ and $\langle \hat{S}^2 \rangle \leq 0.001$ along the entire curve. The decisive factor is thus the quality of the reference determinant and orbitals, not the spin gap.

**Table 3.** $C_2$/STO-3G, (6e, 6o) active space: CASCI singlet energy and singlet–triplet gap on RHF orbitals, RHF reference weight, VQE errors $\Delta E = E_{VQE} - E_{exact}$ ($mE_h$) with RHF orbitals (from $\boldsymbol{\theta} = 0$ and best of four starts, with $\langle \hat{S}^2 \rangle$ of the best state), CASSCF(6,6) energy, and VQE error with CASSCF natural orbitals

| $R$, Å | $E_{CASCI}$, $E_h$ | $\Delta E_{ST}$, $mE_h$ | $w_{ref}$ | $\Delta E$ ($\boldsymbol{\theta}_0 = 0$) | $\Delta E$ (best) | $\langle \hat{S}^2 \rangle$ | $E_{CASSCF}$, $E_h$ | $\Delta E$ (CASSCF NO) |
| --- | --- | --- | --- | --- | --- | --- | --- | --- |
| 1.0 | –74.45992 | 35.9 | 0.734 | 0.43 | 0.43 | 0.000 | –74.47224 | 0.43 |
| 1.1 | –74.59124 | 51.3 | 0.758 | 0.57 | 0.57 | 0.000 | –74.60449 | 0.57 |
| 1.2 | –74.63982 | 60.6 | 0.768 | 0.68 | 0.68 | 0.000 | –74.65429 | 0.67 |
| 1.243 | –74.64454 | 48.7 | 0.768 | 0.75 | 0.75 | 0.000 | –74.65957 | 0.70 |
| 1.3 | –74.64080 | 34.8 | 0.764 | 0.84 | 0.84 | 0.000 | –74.65657 | 0.74 |
| 1.4 | –74.61641 | 15.4 | 0.745 | 1.06 | 1.06 | 0.000 | –74.63329 | 0.78 |
| 1.5 | –74.58066 | 2.1 | 0.707 | 1.33 | 1.33 | 0.000 | –74.59812 | 0.83 |
| 1.6 | –74.55885 | –1.4 | 0.032 | 48.32 | 13.83 | 1.058 | –74.55944 | 0.93 |
| 1.7 | –74.52167 | –4.1 | 0.045 | 37.42 | 10.84 | 1.055 | –74.52216 | 1.10 |
| 1.8 | –74.48834 | –2.0 | 0.052 | 31.06 | 10.67 | 1.044 | –74.48880 | 1.27 |
| 1.9 | –74.46022 | 4.7 | 0.043 | 29.94 | 13.46 | 1.032 | –74.46070 | 1.58 |
| 2.0 | –74.43832 | 15.8 | 0.024 | 34.13 | 16.42 | 1.558 | –74.43919 | 1.61 |

Protocol B also lowers the absolute energies (Fig. 2a), because CASSCF optimizes the orbitals for the correlated wave function. The occupation of the lowest unoccupied natural orbital increases to 0.59 at 2.0 Å, and the natural occupations change character between 1.4 and 1.6 Å, in line with the avoided crossing between the $X^1\Sigma_g^+$ and $B'^1\Sigma_g^+$ states found in FCI calculations [12]. Protocol B reaches chemical accuracy at 11 of 12 geometries (Fig. 2b), and the largest error, 1.61 $mE_h$, occurs at the most stretched point. Orbital optimization therefore plays the same role for VQE as for classical multireference methods, as also found in orbital-optimized UCC approaches [35, 36].

### 3.4 $CH_2S$ Potential Energy Curve

For $CH_2S$ at the equilibrium geometry, the CASCI(6,6) singlet (–431.742941 $E_h$) lies 83.2 $mE_h$ below the lowest triplet (–431.659739 $E_h$), and the (6e, 6o) space gives the correct ground state without modification. Table 4 and Fig. 3 show that the behavior along the C–S stretch is qualitatively different from $C_2$. The RHF reference weight decreases smoothly (0.257–0.952; Fig. 3c), the singlet–triplet gap remains positive (14.2–122.3 $mE_h$), and the protocol A error increases monotonically from 0.16–7.19 $mE_h$, exceeding chemical accuracy from $R$ = 2.0 Å onward (6 of 10 points are within 1.6 $mE_h$). The potential energy curves of $CH_2S$ are shown in Fig. 3a and the VQE errors of both protocols in Fig. 3b. With CASSCF natural orbitals, the error stays within 0.09–1.02 $mE_h$ at all ten geometries, although $n_{LUNO}$ reaches 0.63 at 2.3 Å (Fig. 3c). The two molecules thus illustrate the two typical failure modes of single-reference VQE: an abrupt change of the reference determinant ($C_2$) and a gradual loss of its weight ($CH_2S$). Both are removed by the same orbital choice.

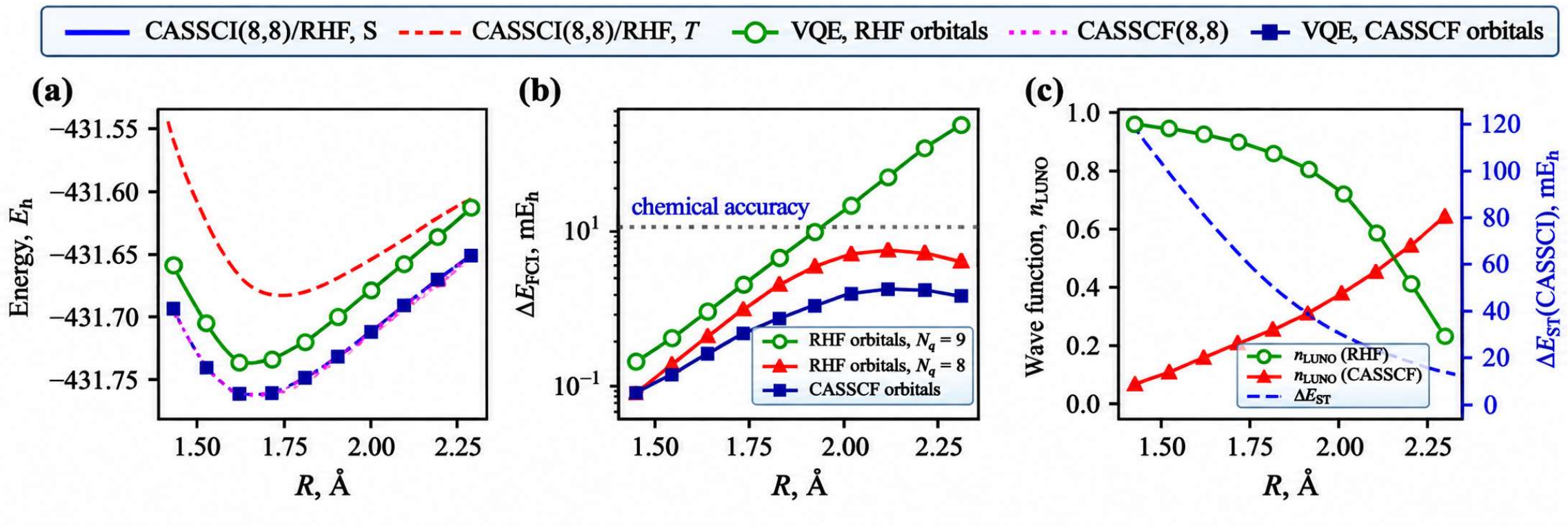

**Fig. 3.** $CH_2S$/STO-3G, (6e, 6o) active space, C–S stretch; panels as in Fig. 2

**Table 4.** $CH_2S$/STO-3G, (6e, 6o) active space, C–S stretch; columns as in Table 3

| $R$(C–S), Å | $E_{CASCI}$, $E_h$ | $\Delta E_{ST}$, $mE_h$ | $w_{ref}$ | $\Delta E$ ($\boldsymbol{\theta}_0 = 0$) | $\Delta E$ (best) | $\langle \hat{S}^2 \rangle$ | $E_{CASSCF}$, $E_h$ | $\Delta E$ (CASSCF NO) |
|---|---|---|---|---|---|---|---|---|
| 1.4 | –431.65765 | 122.3 | 0.952 | 0.16 | 0.16 | 0.000 | –431.69579 | 0.09 |
| 1.5 | –431.71051 | 102.9 | 0.935 | 0.22 | 0.22 | 0.000 | –431.75010 | 0.14 |
| 1.609 | –431.74294 | 83.2 | 0.915 | 0.36 | 0.36 | 0.000 | –431.77123 | 0.24 |
| 1.7 | –431.74121 | 67.9 | 0.893 | 0.53 | 0.53 | 0.000 | –431.77017 | 0.38 |
| 1.8 | –431.72769 | 53.2 | 0.861 | 0.84 | 0.84 | 0.000 | –431.75743 | 0.57 |
| 1.9 | –431.70715 | 41.0 | 0.819 | 1.34 | 1.34 | 0.000 | –431.73790 | 0.79 |
| 2.0 | –431.68290 | 31.3 | 0.751 | 2.15 | 2.15 | 0.000 | –431.71530 | 0.96 |
| 2.1 | –431.65698 | 23.9 | 0.623 | 3.47 | 3.47 | 0.000 | –431.69211 | 1.02 |
| 2.2 | –431.63180 | 18.3 | 0.434 | 5.89 | 5.89 | 0.022 | –431.67005 | 0.95 |
| 2.3 | –431.61061 | 14.2 | 0.257 | 7.76 | 7.19 | 0.505 | –431.65023 | 0.87 |

### 3.5 Initialization and Optimizer Dependence

Table 5 summarizes the optimizer study. At the equilibrium geometries of $C_2$ and $CH_2S$, all four optimizers converge to the same energy from $\boldsymbol{\theta} = 0$ and from random starting points; analytic gradients reduce the number of energy evaluations from 1298 (finite differences) and 5488 (COBYLA) to 19. The Hartree–Fock point is not a stationary point: the gradient norm at $\boldsymbol{\theta} = 0$ is 1.039 $E_\mathrm{h}$ $\mathrm{rad}^{-1}$ for $\mathrm{C_2}$ at 1.243 Å. A dependence on initialization appears only where the reference is poor. For $\mathrm{C_2}$ at 1.6 Å, only 15 of the 117 gradient components are nonzero at $\boldsymbol{\theta} = 0$ (compared with 47 at 1.243 Å), because the remaining excitations are forbidden by the symmetry of the reference determinant.

**Table 5.** Dependence of the VQE error (protocol A, RHF orbitals) on optimizer and initial parameters

| System | Optimizer | $\Delta E$ ($\boldsymbol{\theta}_0 = 0$), $\mathrm{m}E_\mathrm{h}$ | $N_\mathrm{eval}$ | $\Delta E$ (random $\boldsymbol{\theta}_0$), $\mathrm{m}E_\mathrm{h}$ | $N_\mathrm{eval}$ |
| --- | --- | --- | --- | --- | --- |
| $\mathrm{C_2}$, 1.243 Å | L-BFGS-B, analytic gradient | 0.75 | 19 | 0.75 | 31 |
| | L-BFGS-B, finite differences | 0.75 | 1298 | 0.75 | 2006 |
| | SLSQP, finite differences | 0.75 | 1655 | 0.75 | 3314 |
| | COBYLA | 0.75 | 5488 | 0.75 | 6262 |
| $\mathrm{C_2}$, 1.6 Å | L-BFGS-B, analytic gradient | 48.32 | 29 | 13.83 | 129 |
| | L-BFGS-B, finite differences | 48.32 | 2360 | 13.83 | 6372 |
| | SLSQP, finite differences | 48.32 | 2601 | 13.83 | 10512 |
| | COBYLA | 13.83 | 20000[a] | 13.84 | 20000[a] |
| $\mathrm{CH_2S}$, 1.609 Å | L-BFGS-B, analytic gradient | 0.36 | 23 | 0.36 | 33 |
| | L-BFGS-B, finite differences | 0.36 | 1416 | 0.36 | 1888 |
| | SLSQP, finite differences | 0.36 | 2255 | 0.36 | 4269 |
| | COBYLA | 0.36 | 5553 | 0.36 | 6564 |

[a] Maximum number of evaluations reached.

Gradient-based optimizers preserve this symmetry and converge to a constrained minimum 48.3 $\mathrm{m}E_\mathrm{h}$ above CASCI. A random start or the gradient-free COBYLA method breaks the symmetry and reaches 13.8 $mE_h$, at the cost of spin contamination. The “zero-initialization trap” is therefore a symmetry-confinement effect associated with a poor reference [37], not a flat (barren-plateau) landscape [38, 39], and it disappears with a suitable orbital basis.

## 3.6 Basis-Set Extension and Spectroscopic Constants

Fig. 4 and Table 6 show the cc-pVDZ results obtained with protocol B. The potential energy curves near the minima are plotted in Fig. 4a for $C_2$ and in Fig. 4b for $CH_2S$; the VQE points coincide with the CASSCF(6,6) curves on the scale of the plot, and the fitted constants are collected in Table 6. The VQE errors relative to CASSCF(6,6) are 0.49–0.68 $mE_h$ for $C_2$ and 0.10–0.56 $mE_h$ for $CH_2S$, all within chemical accuracy. For $C_2$, VQE gives $r_e$ = 1.2598 Å and $\omega_e$ = 1871 $cm^{-1}$, which deviate from the experimental values [40] by +0.0173 Å and +16 $cm^{-1}$. For $CH_2S$, VQE gives $r_e$(C–S) = 1.6367 Å, +0.0276 Å longer than the semiexperimental value [21]. The VQE equilibrium distances agree with the CASSCF values to within $1.7 \times 10^{-4}$ Å ($C_2$) and $13.2 \times 10^{-4}$ Å ($CH_2S$). The remaining deviations from experiment are thus due to the CASSCF(6,6) model, which lacks dynamic correlation outside the active space and tends to overestimate the length of multiple bonds; RHF, by contrast, gives too short a C=S bond (1.6013 Å).

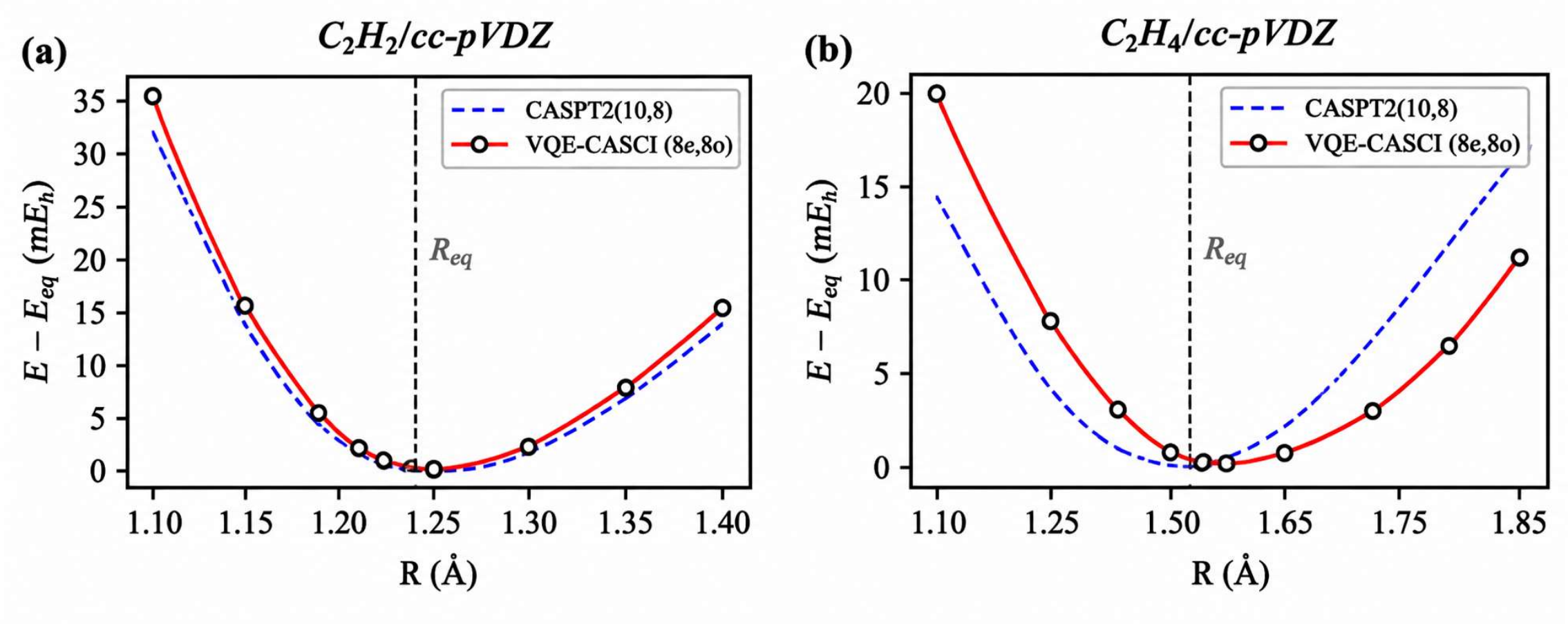

**Fig. 4.** cc-pVDZ potential energy curves near equilibrium for (a) $C_2$ and (b) $CH_2S$: RHF, CASSCF(6,6), and VQE with CASSCF natural orbitals. Energies are relative to the respective minima; the dashed vertical line marks the experimental equilibrium distance [21, 40]

**Table 6.** Spectroscopic constants from cc-pVDZ potential energy curves

| Method | $C_2$: $r_e$, Å | $C_2$: $\omega_e$, $cm^{-1}$ | $CH_2S$: $r_e$(C–S), Å |
| --- | --- | --- | --- |
| RHF | 1.2522 | 1914 | 1.6013 |
| CASCI(6,6), RHF orbitals | 1.2685 | 1814 | 1.6254 |
| CASSCF(6,6) | 1.2600 | 1871 | 1.6381 |
| VQE-UCCSD, CASSCF orbitals | 1.2598 | 1871 | 1.6367 |
| Experiment | 1.2425 [40] | 1854.7 [40] | 1.6091[a] [21] |

[a] Semiexperimental equilibrium value; the $CH_2S$ scan varies $R$(C–S) with the other coordinates fixed.

## 3.7 Hardware Resources

Table 7 and Fig. 5 summarize the transpiled circuits. With all-to-all connectivity, the (6e, 6o) UCCSD circuit requires 9 672 CX gates and has a depth of 11 839. Routing on the 127-qubit heavy-hex coupling map increases the depth 3.2-fold, to 38 244, with 12 927 two-qubit (ECR) gates (Table 7, Fig. 5). With the median error rates of the device model, the estimated fidelity of this circuit is of the order of $10^{-48}$, compared with 0.62 for $H_2$ and $10^{-7}$ for LiH. A circuit fidelity of 0.5 at this error rate allows only about 86 two-qubit gates. Execution of chemically motivated UCCSD circuits of this size on current hardware will therefore require more compact ansätze, such as adaptive [41, 42] or generalized pair [43] constructions, together with error mitigation [44–46].

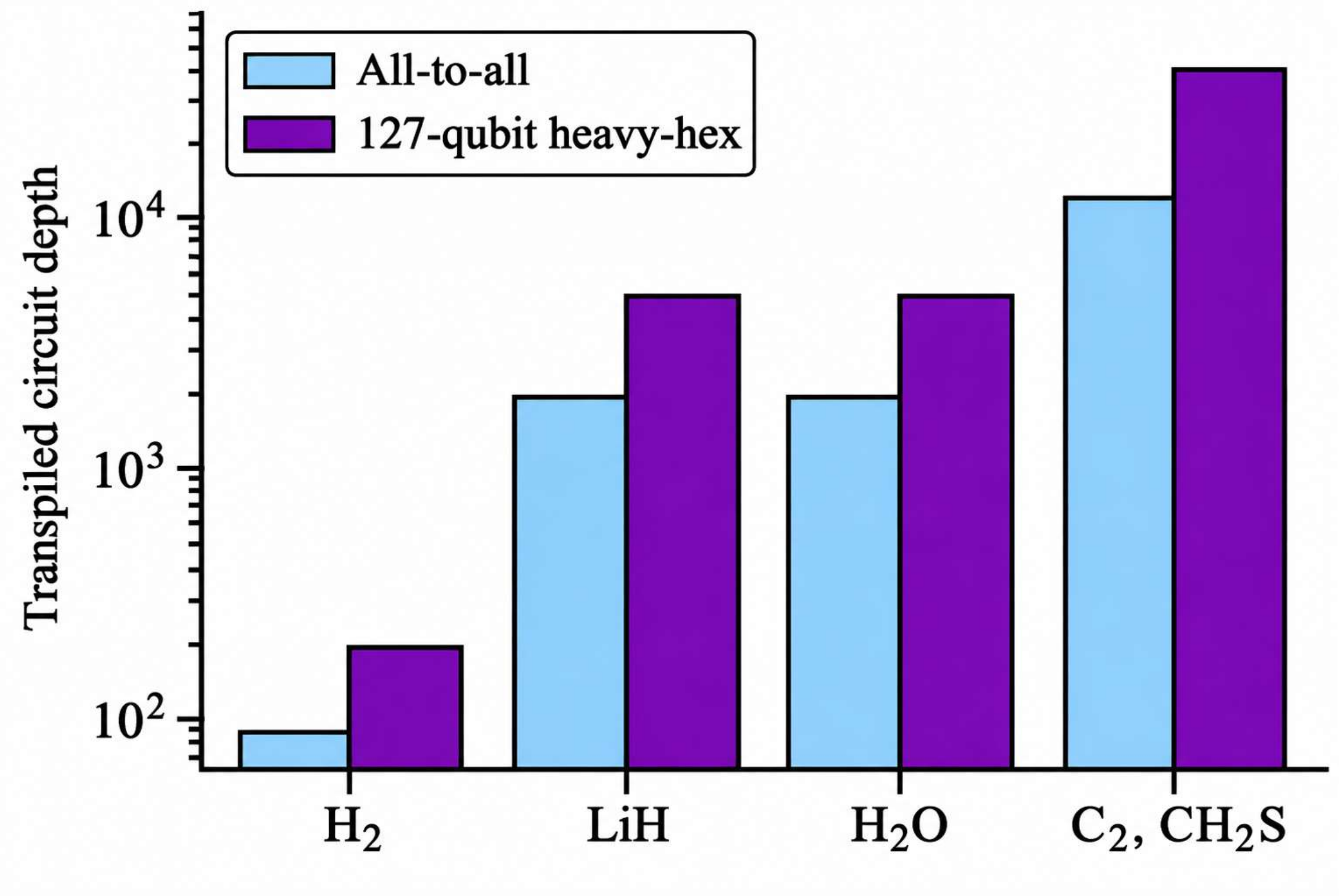

**Fig. 5.** Depth of the transpiled UCCSD circuits for all-to-all connectivity and for the 127-qubit heavy-hex coupling map

**Table 7.** Resources of the transpiled UCCSD circuits and estimated circuit fidelity on the 127-qubit device model

| Molecule | Qubits | Parameters | CX (all-to-all) | Depth (all-to-all) | ECR (heavy-hex) | Depth (heavy-hex) | $F_{est}$ |
| --- | --- | --- | --- | --- | --- | --- | --- |
| $H_2$ | 4 | 3 | 56 | 87 | 56 | 183 | 0.62 |
| LiH | 10 | 24 | 1520 | 1863 | 1646 | 4754 | $9 \times 10^{-7}$ |
| $H_2O$ | 8 | 26 | 1376 | 1783 | 1626 | 4924 | $1 \times 10^{-6}$ |
| $C_2$, $CH_2S$ | 12 | 117 | 9672 | 11839 | 12927 | 38244 | $3 \times 10^{-48}$ |

$F_{est} = (1 - \varepsilon_{2q})^{N2q}(1 - \varepsilon_{1q})^{N1q}$ with median errors $\varepsilon_{2q} = 8.0 \times 10^{-3}$ and $\varepsilon_{1q} = 2.1 \times 10^{-4}$.

### 3.8 Limitations

All energies refer to active-space Hamiltonians and noiseless simulations. The VQE errors quoted here measure how well the one-step UCCSD ansatz solves the active-space problem, not the distance to the exact nonrelativistic energy, which would require larger active spaces or a treatment of dynamic correlation, for example by perturbation theory or coupled-cluster methods [47, 48]. The UCCSD energies depend on the operator ordering [30];

only the default Qiskit ordering was used. Shot noise and hardware noise were not simulated, and the fidelity estimate neglects error mitigation and readout errors.

## 4. CONCLUSIONS

VQE-UCCSD potential energy curves of $C_2$ and $CH_2S$ were computed in (6e, 6o) active spaces after validation on $H_2$, LiH, and $H_2O$. The main conclusions are as follows.(1) For $C_2$, a (4e, 4o) active space predicts a triplet ground state because it contains only one component of the degenerate $1\pi_g$ pair. Active spaces should contain complete sets of degenerate orbitals and be screened with multiroot CASCI calculations that include a spin analysis.(2) With RHF orbitals, VQE is accurate for $C_2$ near equilibrium (0.43–1.33 $mE_h$) but fails for $R \geq 1.6$ Å (10.7–16.4 $mE_h$) because the RHF determinant switches to a symmetry-broken configuration with a weight of only 0.024–0.052 in the exact wave function. The coincident singlet–triplet near-degeneracy is not the cause: spin penalties do not improve the result, and VQE with CASSCF orbitals passes through the same region with pure singlet states.(3) The apparent zero-initialization trap is a symmetry-confinement effect that occurs only with a poor reference; near equilibrium, all optimizers converge to the same energy from $\boldsymbol{\theta} = 0$.(4) CASSCF natural orbitals reduce the VQE error to 0.43–1.61 $mE_h$ for $C_2$ and 0.09–1.02 $mE_h$ for $CH_2S$ over the full range of bond lengths. With the cc-pVDZ basis set, VQE reproduces the CASSCF spectroscopic constants; the remaining deviations from experiment (+0.0173 Å and +16 $cm^{-1}$ for $C_2$, +0.0276 Å for $CH_2S$) reflect the missing dynamic correlation.(5) The 12-qubit UCCSD circuit requires about $1.3 \times 10^4$ two-qubit gates on a heavy-hex device, which is far beyond current hardware capabilities without more compact ansätze and error mitigation.

## FUNDING

This work was not supported by any specific grant from funding agencies in the public, commercial, or not-for-profit sectors.

## CONFLICT OF INTEREST

The author of this work declares that he has no conflicts of interest.

## COMPLIANCE WITH ETHICAL STANDARDS

This article does not contain any studies involving human participants or animals performed by the author.

## DATA AVAILABILITY

All energies, the Python scripts used to generate them, and the transpiled circuit statistics are available from the corresponding author upon reasonable request.

## REFERENCES

1. A. Peruzzo, J. McClean, P. Shadbolt, M.-H. Yung, X.-Q. Zhou, P. J. Love, A. Aspuru-Guzik, and J. L. O'Brien, Nat. Commun. **5**, 4213 (2014). https://doi.org/10.1038/ncomms5213
2. J. R. McClean, J. Romero, R. Babbush, and A. Aspuru-Guzik, New J. Phys. **18**, 023023 (2016). https://doi.org/10.1088/1367-2630/18/2/023023
3. A. Kandala, A. Mezzacapo, K. Temme, M. Takita, M. Brink, J. M. Chow, and J. M. Gambetta, Nature **549**, 242 (2017). https://doi.org/10.1038/nature23879
4. P. J. J. O'Malley, R. Babbush, I. D. Kivlichan, J. Romero, J. R. McClean, R. Barends, et al., Phys. Rev. X **6**, 031007 (2016). https://doi.org/10.1103/PhysRevX.6.031007
5. Google AI Quantum and Collaborators, Science **369**, 1084 (2020). https://doi.org/10.1126/science.abb9811
6. Y. Cao, J. Romero, J. P. Olson, M. Degroote, P. D. Johnson, et al., Chem. Rev. **119**, 10856 (2019). https://doi.org/10.1021/acs.chemrev.8b00803
7. S. McArdle, S. Endo, A. Aspuru-Guzik, S. C. Benjamin, and X. Yuan, Rev. Mod. Phys. **92**, 015003 (2020). https://doi.org/10.1103/RevModPhys.92.015003
8. B. Bauer, S. Bravyi, M. Motta, and G. K.-L. Chan, Chem. Rev. **120**, 12685 (2020). https://doi.org/10.1021/acs.chemrev.9b00829
9. M. Cerezo, A. Arrasmith, R. Babbush, S. C. Benjamin, S. Endo, K. Fujii, J. R. McClean, K. Mitarai, X. Yuan, L. Cincio, and P. J. Coles, Nat. Rev. Phys. **3**, 625 (2021). https://doi.org/10.1038/s42254-021-00348-9
10. J. Tilly, H. Chen, S. Cao, D. Picozzi, K. Setia, Y. Li, E. Grant, L. Wossnig, I. Rungger, G. H. Booth, and J. Tennyson, Phys. Rep. **986**, 1 (2022). https://doi.org/10.1016/j.physrep.2022.08.003
11. K. Bharti, A. Cervera-Lierta, T. H. Kyaw, T. Haug, S. Alperin-Lea, A. Anand, M. Degroote, H. Heimonen, J. S. Kottmann, T. Menke, W.-K. Mok, S. Sim, L.-C. Kwek, and A. Aspuru-Guzik, Rev. Mod. Phys. **94**, 015004 (2022). https://doi.org/10.1103/RevModPhys.94.015004
12. M. L. Abrams and C. D. Sherrill, J. Chem. Phys. **121**, 9211 (2004).
13. A. Karton, Chem. Phys. Lett. **737**, 136810 (2019).
14. P. Su, J. Wu, J. Gu, W. Wu, S. Shaik, and P. C. Hiberty, J. Chem. Theory Comput. **7**, 121 (2011).
15. S. Shaik, D. Danovich, W. Wu, P. Su, H. S. Rzepa, and P. C. Hiberty, Nat. Chem. **4**, 195 (2012). https://doi.org/10.1038/nchem.1263
16. S. Shaik, H. S. Rzepa, and R. Hoffmann, Angew. Chem., Int. Ed. **52**, 3020 (2013).
17. G. Frenking and M. Hermann, Angew. Chem., Int. Ed. **52**, 5922 (2013).

18. D. J. Clouthier and D. A. Ramsay, Annu. Rev. Phys. Chem. **34**, 31 (1983).
19. L. Zhang, Y. Shu, S. Sun, and D. G. Truhlar, J. Chem. Phys. **154**, 094310 (2021).
20. D. R. Johnson, F. X. Powell, and W. H. Kirchhoff, J. Mol. Spectrosc. **39**, 136 (1971).
21. H. S. P. Müller, A. Maeda, S. Thorwirth, F. Lewen, S. Schlemmer, I. R. Medvedev, M. Winnewisser, F. C. De Lucia, and E. Herbst, Astron. Astrophys. **621**, A143 (2019).
22. J. Romero, R. Babbush, J. R. McClean, C. Hempel, P. J. Love, and A. Aspuru-Guzik, Quantum Sci. Technol. **4**, 014008 (2019). https://doi.org/10.1088/2058-9565/aad3e4
23. Q. Sun, T. C. Berkelbach, N. S. Blunt, G. H. Booth, S. Guo, Z. Li, J. Liu, J. D. McClain, E. R. Sayfutyarova, S. Sharma, S. Wouters, and G. K.-L. Chan, Wiley Interdiscip. Rev.: Comput. Mol. Sci. **8**, e1340 (2018).
24. Q. Sun, X. Zhang, S. Banerjee, P. Bao, M. Barbry, N. S. Blunt, et al., J. Chem. Phys. **153**, 024109 (2020). https://doi.org/10.1063/5.0006074
25. W. J. Hehre, R. F. Stewart, and J. A. Pople, J. Chem. Phys. **51**, 2657 (1969).
26. T. H. Dunning, Jr., J. Chem. Phys. **90**, 1007 (1989). https://doi.org/10.1063/1.456153
27. Qiskit Nature Contributors, *Qiskit Nature* (Zenodo, 2023). https://doi.org/10.5281/zenodo.7828767
28. P. Jordan and E. Wigner, Z. Phys. **47**, 631 (1928). https://doi.org/10.1007/BF01331938
29. B. O. Roos, P. R. Taylor, and P. E. M. Siegbahn, Chem. Phys. **48**, 157 (1980). https://doi.org/10.1016/0301-0104(80)80045-0
30. H. R. Grimsley, D. Claudino, S. E. Economou, E. Barnes, and N. J. Mayhall, J. Chem. Theory Comput. **16**, 1 (2020).
31. T. Jones and J. Gacon, arXiv:2009.02823 (2020).
32. R. H. Byrd, P. Lu, J. Nocedal, and C. Zhu, SIAM J. Sci. Comput. **16**, 1190 (1995).
33. I. G. Ryabinkin, S. N. Genin, and A. F. Izmaylov, J. Chem. Theory Comput. **15**, 249 (2019). https://doi.org/10.1021/acs.jctc.8b00943
34. A. Javadi-Abhari, M. Treinish, K. Krsulich, C. J. Wood, J. Lishman, J. Gacon, et al., arXiv:2405.08810 (2024).
35. I. O. Sokolov, P. Kl. Barkoutsos, P. J. Ollitrault, D. Greenberg, J. Rice, M. Pistoia, and I. Tavernelli, J. Chem. Phys. **152**, 124107 (2020).
36. W. Mizukami, K. Mitarai, Y. O. Nakagawa, T. Yamamoto, T. Yan, and Y. Ohnishi, Phys. Rev. Res. **2**, 033421 (2020).
37. B. T. Gard, L. Zhu, G. S. Barron, N. J. Mayhall, S. E. Economou, and E. Barnes, npj Quantum Inf. **6**, 10 (2020).
38. J. R. McClean, S. Boixo, V. N. Smelyanskiy, R. Babbush, and H. Neven, Nat. Commun. **9**, 4812 (2018).
39. M. Cerezo, A. Sone, T. Volkoff, L. Cincio, and P. J. Coles, Nat. Commun. **12**, 1791 (2021).
40. K. P. Huber and G. Herzberg, *Molecular Spectra and Molecular Structure*, Vol. 4: *Constants of Diatomic Molecules* (Van Nostrand Reinhold, New York, 1979).
41. H. R. Grimsley, S. E. Economou, E. Barnes, and N. J. Mayhall, Nat. Commun. **10**, 3007 (2019). https://doi.org/10.1038/s41467-019-10988-2

42. H. L. Tang, V. O. Shkolnikov, G. S. Barron, H. R. Grimsley, N. J. Mayhall, E. Barnes, and S. E. Economou, PRX Quantum **2**, 020310 (2021).
43. J. Lee, W. J. Huggins, M. Head-Gordon, and K. B. Whaley, J. Chem. Theory Comput. **15**, 311 (2019).
44. K. Temme, S. Bravyi, and J. M. Gambetta, Phys. Rev. Lett. **119**, 180509 (2017).
45. A. Kandala, K. Temme, A. D. Córcoles, A. Mezzacapo, J. M. Chow, and J. M. Gambetta, Nature **567**, 491 (2019). https://doi.org/10.1038/s41586-019-1040-7
46. S. Endo, S. C. Benjamin, and Y. Li, Phys. Rev. X **8**, 031027 (2018).
47. G. D. Purvis and R. J. Bartlett, J. Chem. Phys. **76**, 1910 (1982).
48. K. Raghavachari, G. W. Trucks, J. A. Pople, and M. Head-Gordon, Chem. Phys. Lett. **157**, 479 (1989).